\documentclass[twocolumn]{aastex631}
\usepackage{amsmath}
\newcommand{\dm}{\mathrm{DM}}
\newcommand{\dmu}{\mathrm{pc\,cm^{-3}}}
\newcommand{\rv}{R_{\rm vir}}
\newcommand{\dmexc}{\dm_{\rm exc}}
\newcommand{\dmhalo}{\dm_{\rm halo}}
\newcommand{\dmcool}{\dm_{\rm cool}}
\newcommand{\dmhot}{\dm_{\rm hot}}
\newcommand{\dmbg}{\dm_{\rm bg}}
\newcommand{\dmsc}{\delta\dm_{\rm sc}}
\newcommand{\ds}{\mathrm{DS}}
\newcommand{\doff}{\mathrm{D}}
\newcommand{\ts}{\tau_{600}}
\newcommand{\mass}{\log_{10}(M_\star/M_\odot)}
\newcommand{\unitf}{\mathrm{pc}^{-2/3}\,\mathrm{km}^{-1/3}}
\shorttitle{Scattering and the halo gas census}
\shortauthors{Zhai, Wang, \& Dai}
\begin{document}
\title{Scattering Can Mimic a Deficit of Halo Gas in Fast Radio Burst Surveys}
\correspondingauthor{F. Y. Wang}
\email{fayinwang@nju.edu.cn}
\author[0000-0001-7176-8170]{Dao-Hong Zhai}
\affiliation{School of Astronomy and Space Science, Nanjing University, Nanjing 210093, China}
\author[0000-0003-4157-7714]{F. Y. Wang}
\affiliation{School of Astronomy and Space Science, Nanjing University, Nanjing 210093, China}
\affiliation{Key Laboratory of Modern Astronomy and Astrophysics (Nanjing University), Ministry of Education, Nanjing 210093, China}
\author[0000-0002-7835-8585]{Z. G. Dai}
\affiliation{Department of Astronomy, School of Physical Sciences, University of Science and Technology of China, Hefei 230026, China}

\begin{abstract}
Fast radio bursts (FRBs) probe ionized gas in galaxy halos through their dispersion measures (DMs). Hot gas can supply most of the halo DM, while small-scale electron density fluctuations in cool clouds scatter the pulses. Where the phases overlap in projection, scattering can hide the bursts behind the largest hot gas columns. Long scattering tails in the surviving bursts help constrain cloud coverage. We analyze 1,290 CHIME/FRB Catalog 2 sightlines and 20,429 nearby galaxies. We compare covering fractions \(f=1\) and \(1/4\) at a mean cool column of \(8\,\dmu\) per virial disk. Within each DM bin, we fix the observed burst counts by position and the total number of long tails. For the adopted scattering strength and source distances, the tail locations favor \(f=1/4\) at about 99\% confidence. To quantify the bias, we simulate the same bursts with and without halo scattering. At \(f=1/4\), scattering removes 20\% of the background bursts detectable with halo dispersion alone. The lost sightlines carry 63\% of the summed cool column. After scattering, halos with smooth hot gas add \(18\,\dmu\) to the difference in mean DM inside and outside their virial radii. Placing the same hot mass entirely on sightlines covered by clouds lowers this contribution to \(12\,\dmu\). A smooth halo with half as much hot gas gives nearly the same signal. With equal priors, counts, tails, and DMs together identify the correct hot gas model in only 56.5\% of simulations. Ignoring scattering can thus overstate the loss of hot gas to feedback.
\end{abstract}
\keywords{Fast radio bursts --- Circumgalactic medium --- Radio transient sources --- Interstellar scattering}

\section{Introduction}

Fast radio bursts (FRBs) are luminous, millisecond-duration radio transients observed predominantly at extragalactic distances \citep{Lorimer2007,Thornton2013,Zhang2023Review}. Because their dispersion measures (DMs) trace cosmic free-electron columns, they are promising cosmological probes \citep{Wang2026}. FRBs constrain both the cosmic baryon density \citep{Macquart2020,Yang2022} and the distribution of ionized gas between galaxy halos and the intergalactic medium \citep{WangWei2023,Khrykin2024,connor25,Zhai2026SZ}. These columns include contributions from the circumgalactic medium (CGM) of the Milky Way \citep{Lei2026,LiuHalo2026,WangHalo2026} and of individual foreground galaxies \citep{prochaska19,AnnaThomas2025}. Comparisons across sightlines show excess DM toward nearby galaxies \citep{Connor2022,WuMcQuinn2023} and hints of a similar excess toward galaxy groups \citep{WangFang2026}. The scale dependence of this DM--galaxy correlation can reveal how feedback redistributes gas \citep{Hussaini2025,McCarty2026,shirasaki26,wang26,zhai26}.

For massive galaxies within 50 Mpc, \citet{khadir} found a mean DM excess of \(119\pm44\,\dmu\). In a larger volume, they also noted a scarcity of high-DM bursts near galaxies in their highest stellar mass bin. A small DM excess could arise if feedback pushes gas outward or if bursts behind the largest electron columns escape detection.

Electron density fluctuations along the line of sight can scatter radio pulses \citep{Chawla2022,Wang2022}. In simulations, foreground halos disperse and scatter FRB pulses \citep{Mo2025}. Consider cool, dense clouds that form as gas fragments at \(\sim10^4\) K in a hot atmosphere near the virial temperature \citep{mccourt18,vedantham19,lapiner}. Turbulence within the clouds produces small-scale fluctuations in electron density. The local fluctuation parameter \(\widetilde F\) combines their fractional variance with the inner and outer scales of the turbulence \citep{ocker25,jow}. These fluctuations deflect radio waves along paths of different lengths, broadening the pulse and lowering its peak flux. When a burst falls below the detection threshold, we lose our measurement of the entire column, including the hot gas along that sightline.

Scattering can therefore reduce burst counts, as seen toward Cygnus X \citep{patil}, and leave long tails on detectable pulses. Galaxy--FRB pair counts \citep{shirasaki26} and burst rates and profiles toward clusters \citep{sammons26} probe these complementary signatures. In simulations, removing high-DM bursts strongly suppresses the DM--galaxy correlation, while scattering confined near galaxy centers has little effect \citep{chengbias}. DM-dependent sensitivity also affects feedback constraints at known source redshifts \citep{sharmaselection}.

In our reference model, diffuse hot gas supplies most of the halo DM, while cool clouds dominate scattering. We use burst counts and long tails to distinguish two cloud covering fractions at fixed mean cool column. Simulating the same bursts with and without scattering reveals which sightlines we lose and how much hot gas they probe. We then test whether projected overlap between the two phases can mimic halving the hot gas mass.

\section{FRB Sample and Foreground Galaxies}
\label{sec:data}

We compare burst counts, scattering tails, and DMs inside and outside the projected virial radii of nearby galaxies. We use CHIME/FRB Catalog 2 (hereafter Catalog 2), its intensity spectra, exposure map, and localization maps \citep{cat2,cat2data}. After excluding bursts flagged for nonstandard operation, sidelobe detection, or discovery by citizen scientists, we take the first listed component of the earliest remaining burst from each of 3,296 sources. Requiring \(|b_{\rm Gal}|\ge25^\circ\) and DM at least \(100\,\dmu\) above the NE2001 Galactic disk contribution \citep{ne2001} leaves 2,019 sources. Of these, 1,290 meet the signal-to-noise ratio (S/N) threshold of 12 used to calibrate the Bonsai search \citep{selection}.

\begin{figure}[!t]
\centering\includegraphics[width=\columnwidth]{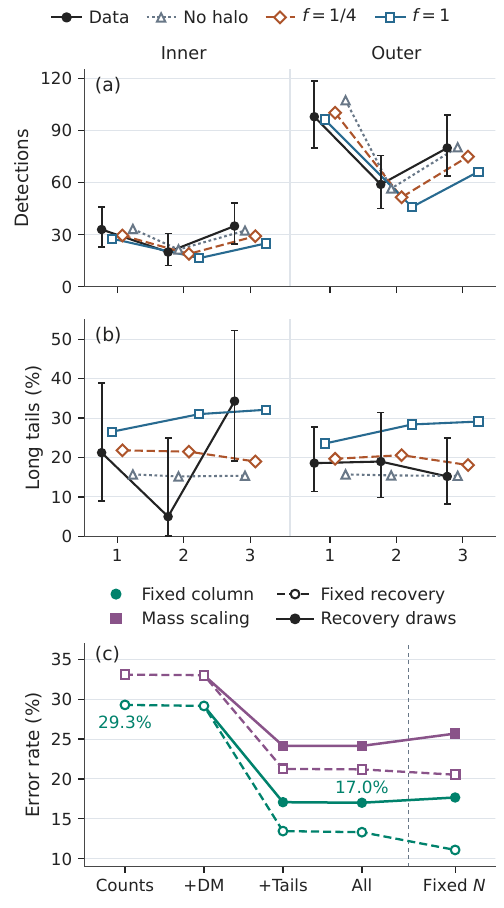}
\caption{Long scattering tails help distinguish cloud covering fractions.
(a) Catalog 2 detections and (b) fraction of classified bursts with \(\ts>3\) ms. Inner and outer bins meet at \(\rv/2\). Galaxy distance bins 1--3 span 0.5--20, 20--50, and 50--100 Mpc. Bars give exact 95\% binomial intervals. Both cloud models have the same mean cool column. We normalize all models to 1,290 detections including controls.
(c) We simulate surveys assuming \(f=1\) and \(f=1/4\) in turn and average the two probabilities of choosing the wrong model. We compare counts by position alone, split by DM (+DM), by tail classification (+Tails), or by both (All). Fixed \(N\) compares tail locations at fixed counts by position and DM and fixed tail totals per DM bin. Circles fix the mean cool column. Squares scale gas masses with halo mass. Open symbols fix the calibration for recognizing long tails. Filled symbols include its uncertainty.}
\label{fig:joint}
\end{figure}

For the extragalactic DM, \(\dmexc\), we also subtract the mean Galactic halo contribution of \(43\,\dmu\) \citep{yt20}. This constant cancels in mean differences and puts the cut at \(\dmexc\ge57\,\dmu\). Since many tails are unresolved, we count long tails with scattering times \(\ts>3\) ms at 600 MHz. Scaling as \(\nu^{-4}\), this corresponds to 15.16 ms at the catalog frequency of 400.1953125 MHz. Of the 1,290 bursts, 237 have long tails and 1,039 have no detected long tail. The 14 unclassified bursts enter the counts but are excluded from the fractions in Figure~\ref{fig:joint}b.

We select 20,429 galaxies from the Heraklion Extragalactic Catalogue (HECATE v1.1) \citep{hecate} with \(10\le\mass\le11.5\) and luminosity distances \(0.5\le D_L/{\rm Mpc}<100\). Stellar mass sets each aperture's virial radius \(\rv\) (Appendix~\ref{app:sky}). Where apertures overlap, we assign each burst to the galaxy with the smallest impact parameter \(b=D_A\sin\theta\), with angular-diameter distance \(D_A\) and angular separation \(\theta\). In each galaxy distance range (0.5--20, 20--50, and 50--100 Mpc), we separate the inner disk (\(b<\rv/2\)) from the outer annulus (\(\rv/2\le b<\rv\)). These six aperture bins and a control sample outside all apertures define seven mutually exclusive position bins.

We find 325 bursts inside the apertures and 965 outside. The long-tail fractions are similar, 61/322 inside and 176/954 outside (Figure~\ref{fig:joint}). Across all detections, the mean \(\dmexc\) is 560.1 inside and \(578.1\,\dmu\) outside. Adding standard errors in quadrature gives a difference consistent with zero, \(-17.94\pm25.75\,\dmu\). As a check, we use NE2025 for the disk and estimate the Galactic halo DM along each sightline. This gives \(-15.96\pm25.76\,\dmu\) for the same bursts (Appendix~\ref{app:compare}).

\section{Modeling Scattering Bias}
\label{sec:model}

The observed DM difference depends on which sightlines cross a halo and which bursts remain detectable. A burst projected inside an aperture can lie in front of the galaxy. Localization errors can also place a true crossing in the control sample. In our simulations the measured position sets the bin, while the true position and distance determine which halos the sightline crosses. We exclude the host and count each sightline through one or more foreground halos as one true crossing.

We simulate the same bursts and galaxies in three states. In state~0 the target galaxies define apertures only. In D we add halo dispersion and reevaluate the DM cut and trigger probability. In DS we also add scattering by the cool clouds. In both D and DS, \(\dmexc=\dmhalo+\dmbg\). The target halos contribute \(\dmhalo=\dmcool+\dmhot\), summed over all intervening targets with each rest-frame column divided by \(1+z_\ell\) at halo redshift \(z_\ell\). The background \(\dmbg\) includes the host, intergalactic gas, and residual foregrounds.

To match the observations, we sort detections by measured position and give each equal weight. For any quantity \(X\) in state \(j\), we define
\begin{equation}
 \Delta_j X = \langle X\rangle_{j,{\rm in}} - \langle X\rangle_{j,{\rm out}} .
\end{equation}
Even in state~0, the two samples can have different mean DMs. In the simulations we subtract this baseline to isolate the contribution of the target halos to the stacked DM excess,
\begin{equation}
 d_j = \Delta_j\dmexc - \Delta_0\dmexc .
\end{equation}
Scattering leaves each burst's DM unchanged but alters which bursts enter the means. Its effect on the stack is
\begin{multline}
 \dmsc \equiv d_{\ds}-d_{\doff} \\
 = (\Delta_{\ds}-\Delta_{\doff})\,\dmhalo
   +(\Delta_{\ds}-\Delta_{\doff})\,\dmbg .
 \label{eq:stack}
\end{multline}
The first term measures the change in the halo contribution. The second measures the change in the DM accumulated elsewhere.

Let \(q\) be the probability that a burst detectable in D remains detectable in DS. Weighting the D sample by \(q\) inside or outside the apertures gives
\begin{equation}
 \langle X\rangle_{\ds}-\langle X\rangle_{\doff}
 =\frac{{\rm Cov}_{\doff}(X,q)}{\langle q\rangle_{\doff}} .
 \label{eq:cov}
\end{equation}
Each sample retains a fraction \(\langle q\rangle_{\doff}\) of its bursts on average. For a fixed total number of detections, counts constrain ratios of these fractions. However, the DM bias depends on which bursts are lost. For example, losing 20\% at random leaves the expected mean DM unchanged. If the same fraction is lost preferentially behind large halo columns, \(\dmhalo\) and \(q\) are negatively correlated and the surviving bursts have a lower mean \(\dmhalo\). If bursts with large \(\dmbg\) are more likely to survive, their higher background DM can offset this decrease (Section~\ref{sec:bias}).

\subsection{Dispersion and Scattering by Halo Gas}
\label{sec:gas}

Diffuse hot gas can dominate the DM because the path through it is long. For a path \(l\) through gas of uniform mean electron density \(n_e\), the rest-frame contribution is \(\dm=n_e l\). At fixed observing frequency, redshift, and geometry, the scattering delay scales as \(\tau_{\rm sc}\propto\widetilde F n_e^2 l\) \citep{jow}. Thus at equal DM and \(\widetilde F\), the denser gas scatters more strongly. We include both phases in the DM and neglect scattering by the diffuse hot phase.

Following \citet{jow}, we model the cool gas as spherical clouds of radius 10 pc with electron density \(n_{e,{\rm c}}=0.01\,{\rm cm^{-3}}\) and \(\widetilde F=10^{-3}\,\unitf\). The covering fraction \(f\) is the probability of hitting a cloud complex within \(\rv\), independent of impact parameter and of hits in other halos. On covered sightlines we adopt two mean path lengths through cool gas, \(\bar l=0.8\) and \(3.2\) kpc \citep[Figure~1 of][]{jow}. These yield mean cool columns of 8 and \(32\,\dmu\), respectively. Fixing the mean over each virial disk at \(f n_{e,{\rm c}}\bar l=8\,\dmu\) then gives our benchmark covering fractions \(f=1\) and \(1/4\). We test changes in cloud radius, density, and scattering strength in Section~\ref{sec:strength} and Appendix~\ref{app:sky}.

We set the nonstellar baryon budget to \(M_{\rm ns}=(\Omega_b/\Omega_m)M_{200c}-M_\star\) using the cosmic baryon fraction from \citet{planck}. The mass \(M_{200c}\) lies within \(R_{200c}\), where the enclosed mean density is 200 times the critical density. In the fixed-column model we subtract the cool gas mass and assign half the remainder to hot gas. In a second model both phases scale with halo mass, with 10\% of \(M_{\rm ns}\) in cool gas and 40\% in hot gas. We omit the remaining baryons from the halo DM and scattering calculations. Our reference hot atmosphere is smooth and centrally concentrated (Appendix~\ref{app:sky}). To test how much hot gas scattering can hide, we vary its projected overlap with clouds at fixed mass (Section~\ref{sec:overlap}).

\subsection{Survey Selection}
\label{sec:selection}

We resample right ascensions for the 1,290 sightlines according to CHIME exposure, preserving declination, Galactic latitude range, and localization uncertainties. We account separately for bursts in nearby cataloged hosts (Appendix~\ref{app:sky}). Among the 965 controls, 295 are unlikely to cross a target halo. We use these as field templates. We group the 1,290 sightlines and the templates into eight bins in DM after Galactic disk subtraction. Each simulated burst draws its background DM, pulse width, initial scattering time, and S/N together from one template in its bin. We include six more templates just below the DM cut (Appendix~\ref{app:select}).

Source distance determines which galaxies intervene and how much delay each produces. Most bursts lack redshifts, so we draw distances independently of pulse properties within each bin using 94 localized FRBs with spectroscopic host redshifts. These calibrators meet the same latitude and DM cuts across surveys. To test the distance distribution, we give nearby sources more weight and use only CHIME calibrators where available (Appendix~\ref{app:sky}).

We model detection and tail recognition separately. CHIME/FRB injections calibrate the trigger probability against fluence, total DM, intrinsic width, and scattering time \citep{selection,selectioncode}. Uncertain positions in the beam lead us to average over incident fluences \(\mathcal F\) with \(N(>\mathcal F)\propto\mathcal F^{-1.07}\). We test a steeper slope at high DM (Section~\ref{sec:profiles}). For total \(\ts>30\) ms or other inputs outside the calibration, we retain the last calibrated probability and test the full range of survival fractions (Appendix~\ref{app:select}).

Since the templates have already triggered, we weight each by the ratio of its fluence-averaged trigger probabilities with and without the foreground gas. Summing the weights after the DM cut predicts counts by position. For long-tail counts we further weight each detection by the probability of recognizing a long tail (tail recovery), calibrated by injecting pulses into Catalog 2 noise. We add foreground delays to the initial scattering time and test this approximation with two screens (Section~\ref{sec:screen}).

\section{Results}
\label{sec:results}

\subsection{Cloud Coverage from Counts and Long Tails}
\label{sec:coverage}

For the adopted scattering strength and source distances, the data favor quarter coverage (\(f=1/4\), Figure~\ref{fig:joint}a,b). Inside the virial apertures we find 325 bursts, 61 with long tails. We normalize both models to 1,290 detections including controls. At fixed mean cool column, full coverage predicts fewer detections (278) and more long tails (75). Quarter coverage brings both counts closer to the data, with 305 detections and 59 long tails.

However, both models predict a higher fraction of bursts with \(\dmexc\ge500\,\dmu\) inside the apertures than outside, while we observe the opposite. To isolate the information in the tails, we fix the observed burst counts by position and the total number of long tails within each of three DM bins. We then compare the distribution of these tails across the seven position bins. Full coverage still predicts too many inside the apertures. The observed distribution favors \(f=1/4\) even allowing for uncertainty in tail recovery (one-sided \(p=0.010\) under full coverage, Appendix~\ref{app:likelihood}).

Long tails add more information than DMs because they reveal broadening in bursts that still trigger. We quantify this gain by simulating each covering fraction in turn and averaging the two probabilities of choosing the wrong model (Figure~\ref{fig:joint}c). At fixed mean cool column, counts by position alone select the wrong model in 29.3\% of surveys. Splitting the counts by DM barely changes this rate (29.2\%). Splitting them by long-tail classification lowers it to 17.1\%, even allowing for uncertainty in tail recovery. Using both classifications gives 17.0\%. This gain from tails persists with recovery held fixed and when gas masses scale with halo mass.

\subsection{Electron Columns along Missed Sightlines}
\label{sec:loss}

\begin{figure}[!ht]
\centering\includegraphics[width=\columnwidth]{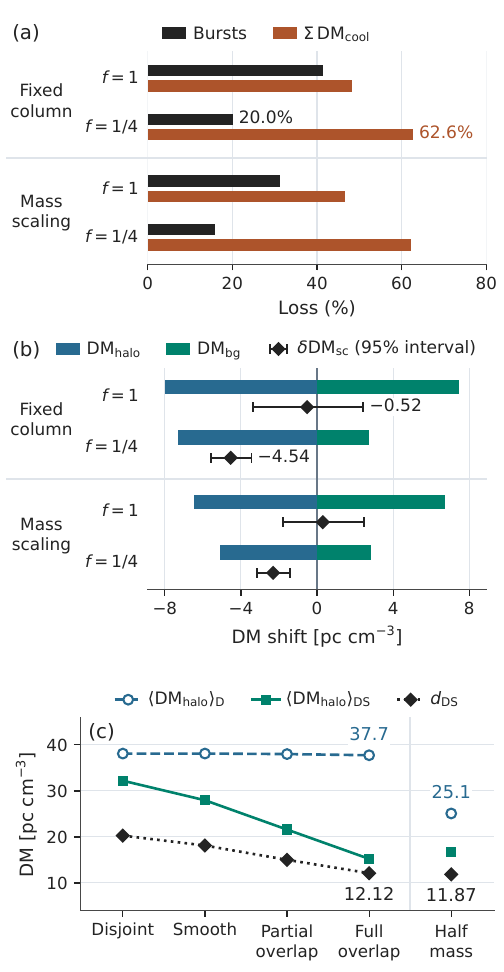}
\caption{Scattering preferentially hides large electron columns.
(a) Fractions of bursts and summed cool column lost to scattering among true crossings detectable with halo dispersion alone.
(b) Bars show how the halo and background terms contribute to \(\dmsc\) (Equation~\ref{eq:stack}). Diamonds give their sum, with central 95\% intervals from 4,096 paired resamples of field templates within DM bins.
(c) Mean halo DM on detected crossings and stacked excess \(d_{\ds}\) at \(f=1/4\). The first four models vary projected overlap at fixed hot mass. Partial and full overlap redistribute 50\% and 100\% of that mass onto covered sightlines. The last model halves the smooth hot column.}
\label{fig:transfer}
\end{figure}

Reducing cloud coverage hides fewer bursts but removes a larger share of the summed cool column (Figure~\ref{fig:transfer}a and Table~\ref{tab:transfer}). We consider simulated true crossings detectable with halo dispersion alone. At fixed mean cool column, reducing \(f\) from 1 to \(1/4\) lowers the burst loss from 41.4\% to 20.0\%. The share of the summed cool column lost rises from 48.2\% to 62.6\%. At \(f=1/2\), the corresponding losses are 30.2\% and 54.8\%.

At full coverage, most sightlines through a single halo sample nearly the same cool column. At \(f=1/4\), 75\% of single-halo sightlines miss the clouds entirely. The others encounter an average of \(32\,\dmu\) of cool gas and are much more likely to fall below the detection threshold.

Across all crossings, including those through multiple halos, the surviving 80.0\% of bursts probe just 37.4\% of the summed cool column. The mean \(\dmcool\) thus falls from 12.0 to \(5.6\,\dmu\). For smooth hot gas, the mean \(\dmhot\) falls from 26.1 to \(22.4\,\dmu\), bringing the mean \(\dmhalo\) from 38.1 to \(28.0\,\dmu\).

\begin{deluxetable}{clrrrrr}[!t]
\tablewidth{\columnwidth}
\tabletypesize{\footnotesize}
\tablecaption{Scattering Losses and the Stacked DM Excess\label{tab:transfer}}
\tablehead{
\colhead{$f$} & \colhead{Hot Gas} & \colhead{$L_{\rm FRB}$} & \colhead{$L_{\rm cool}$} & \colhead{$L_{\rm hot}$} & \colhead{$d_{\rm D}$} & \colhead{$d_{\rm DS}$} \\
\colhead{} & \colhead{} & \colhead{(\%)} & \colhead{(\%)} & \colhead{(\%)} & \multicolumn{2}{c}{($\dmu$)}}
\startdata
$1$   & Smooth       & $41.4$ & $48.2$ & $55.7$ & $22.47$ & $21.95$ \\
$1/4$ & Smooth       & $20.0$ & $62.6$ & $31.6$ & $22.67$ & $18.13$ \\
$1/4$ & Full overlap & $20.0$ & $62.4$ & $70.1$ & $23.10$ & $12.12$ \\
$1/4$ & Half mass    & $20.1$ & $62.7$ & $31.7$ & $14.60$ & $11.87$ \\
\enddata
\tablecomments{At each cloud covering fraction $f$, the mean cool column is $8\,\dmu$. Among true crossings detectable with halo dispersion alone (D), $L_{\rm FRB}$ is the fraction lost when we add scattering (DS). These sightlines carry fractions $L_{\rm cool}$ and $L_{\rm hot}$ of the summed cool and hot columns in D. Full overlap places all the hot gas on covered sightlines. Half mass retains the smooth profile with half as much hot gas. The $d_j$ give the increase in the stack at measured positions relative to state~0.}
\end{deluxetable}

\subsection{Bias in the Stacked DM Excess}
\label{sec:bias}

At \(f=1/4\), the \(10.1\,\dmu\) drop in mean \(\dmhalo\) on true crossings has a smaller effect on the stack (Figure~\ref{fig:transfer}b). Binning by measured position places some foreground bursts inside the apertures and some true crossings in the control sample. The \(\dmhalo\) term in Equation~\ref{eq:stack} is then \(-7.3\,\dmu\). The \(\dmbg\) term offsets about \(2.8\,\dmu\) of this loss, leaving \(\dmsc=-4.54\,\dmu\). At \(f=1\), the two terms nearly cancel, giving \(\dmsc=-0.52\,\dmu\).

Why does the background DM rise? At high DM, dispersion within a frequency channel already broadens the pulse, so an extra delay can cause a smaller fractional loss of S/N. To test this effect, we add the same 3 ms delay at 600 MHz to all 295 field templates without changing their DMs. Bursts with higher DMs preferentially survive, raising the mean DM of the field sample by \(19.2\,\dmu\) (Appendix~\ref{app:select}).

\subsection{Hot Gas Hidden by Scattering in Cool Clouds}
\label{sec:overlap}

At \(f=1/4\), increasing the projected overlap of the two phases more than doubles the share of the hot column lost while the burst loss stays near 20\% (Table~\ref{tab:transfer}). With smooth hot gas, missed sightlines carry 31.6\% of the summed hot column. With full overlap, we place the same hot mass entirely on sightlines covered by cool clouds. The missed share then rises to 70.1\%. Scattering lowers the mean \(\dmhot\) on detected crossings from 25.8 to \(9.6\,\dmu\). The mean \(\dmhalo\) falls by 60\%, compared with 27\% for smooth gas.

Scattering makes full overlap difficult to distinguish from a genuine reduction in hot gas mass (Figure~\ref{fig:transfer}c). At fixed hot mass, \(d_{\ds}\) falls from \(18.13\,\dmu\) for smooth gas to \(12.12\,\dmu\) for full overlap. A smooth atmosphere with half the hot mass gives \(11.87\,\dmu\). The full-overlap and half-mass models differ by \(8.50\,\dmu\) in the stack without scattering and only \(0.25\,\dmu\) with scattering. With equal priors and fixed tail recovery, counts, long tails, and DMs together identify the correct model in only 56.5\% of simulated surveys (Appendix~\ref{app:likelihood}).

\section{Conclusions and Discussion}
\label{sec:discussion}

Our main conclusion is that scattering by cool clouds can make a halo appear deficient in hot gas. At \(f=1/4\), scattering removes 20\% of simulated background bursts detectable with halo dispersion alone. The missed sightlines carry most of the cool electron column and, with full overlap, most of the hot column as well. At fixed hot mass, full overlap lowers the stacked DM excess by about \(6\,\dmu\) relative to a smooth halo, nearly as much as halving the hot mass of the smooth halo.

Long tails in the surviving bursts help constrain cloud coverage. In simulated surveys, adding long tails to burst counts reduces the error rate for distinguishing the two covering fractions from 29\% to 17\%. For the adopted scattering strength and source distances, the tail locations in Catalog 2 favor \(f=1/4\) over \(f=1\).

We next examine how the scattering strength affects the inferred cloud coverage and how the gas distribution and survey response shape the DM bias.

\subsection{Cloud Coverage and Scattering Strength}
\label{sec:strength}

The long-tail fractions inside and outside the apertures differ by only 0.5 percentage points, disfavoring models that predict a large excess near galaxies. A separate search within 250 kpc across 51 models found no significant foreground scattering signal (global \(p=0.138\), Appendix~\ref{app:likelihood}).

\begin{figure}[!t]
\centering\includegraphics[width=\columnwidth]{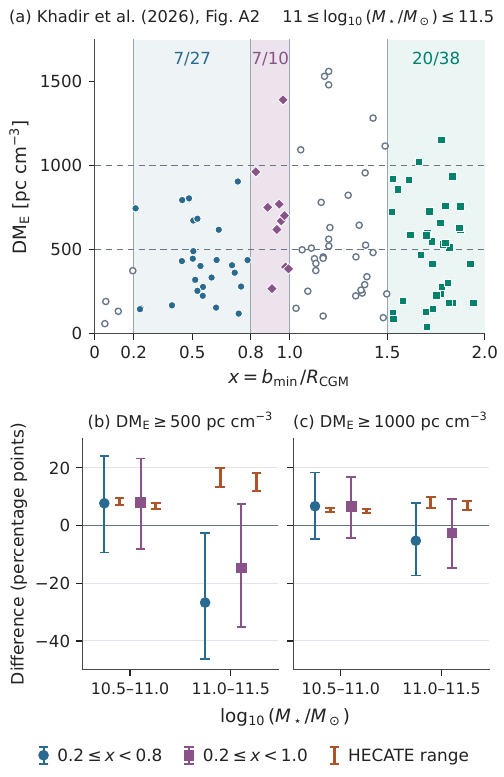}
\caption{Near the most massive galaxies, the apparent deficit of high-DM bursts weakens as the aperture expands. All four reference models predict an excess.
(a) We group the points from the highest mass bin in Figure~A2 of \citet{khadir} by \(x=b_{\min}/R_{\rm CGM}\). Each ratio gives the fraction with \(\dm_{\rm E}\ge500\,\dmu\) in the shaded interval. Expanding the aperture adds purple diamonds to blue circles. Green squares mark controls. Open circles lie outside these intervals.
(b,c) High-DM fraction in each aperture minus that at \(1.5\le x<2\). Error bars give pointwise 95\% Newcombe intervals assuming independent points. Orange bars span predictions for both covering fractions and both gas prescriptions at exact positions (Appendix~\ref{app:compare}).}
\label{fig:mass}
\end{figure}

Full coverage remains viable for weaker scattering. At fixed cool column, the delay depends on mean electron density and its fluctuations. For the Milky Way's Perseus arm, \citet{Amouyal2026} improved the fit to FRB scattering by lowering the NE2025 fluctuation parameter at fixed electron density. To test weaker fluctuations, we divide foreground delays by 6 in both halo models. With tail recovery fixed, the one-sided \(p\)-value for full coverage from the tail locations rises from 0.0011 to 0.33. The cloud radius has little effect because covered sightlines typically cross many clouds (Appendix~\ref{app:sky}).

\begin{figure*}[t]
\centering\includegraphics[width=\textwidth]{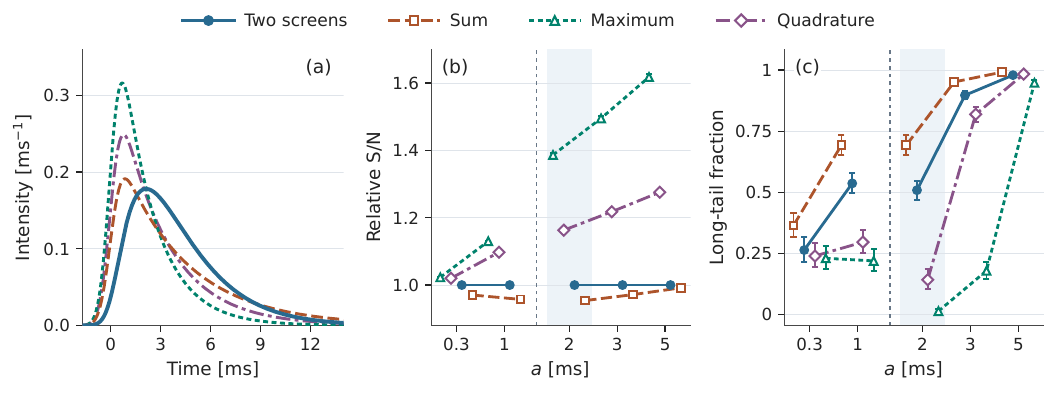}
\caption{Replacing two scattering screens with one of equal total delay can leave the S/N nearly unchanged while overpredicting the long-tail fraction.
(a) A Gaussian pulse of intrinsic full width at half maximum 1.2 ms broadened at 600 MHz by two 2 ms exponential responses or one with their sum, maximum, or quadrature sum as its timescale.
(b) Matched-filter S/N relative to the two-screen pulse, whose offline S/N is 18 for each delay pair.
(c) Fraction classified as having \(\ts>3\) ms. Each comparison uses identical fluence, spectral envelope, masks, and noise. In (b) and (c) we vary the first delay \(a\), with \(b=3\) ms to the left of the dashed line and \(b=a\) to the right. Shading marks the case in (a). Symbols are offset for clarity. Each point uses 1,728 trials weighted equally by source. Bars give 95\% intervals from 10,000 paired source resamples.}
\label{fig:screen}
\end{figure*}

\subsection{Gas Profiles and Survey Sensitivity}
\label{sec:profiles}

The full-overlap and half-mass models give similar DM signals, but both overpredict the relative abundance of high-DM bursts near galaxies (Appendix~\ref{app:likelihood}). Adding back the simulated baseline of \(14.49\,\dmu\) gives a mean DM difference of about \(26.5\,\dmu\) for both, compared with the measured \(-17.94\pm25.75\,\dmu\).

The radial distribution of clouds matters even when the hot gas is smooth. With a uniform mean cool column, surviving bursts retain 79.6\% of the mean halo DM at full coverage and 73.4\% at quarter coverage. When the cool column follows the centrally concentrated hot gas profile, full coverage preferentially removes bursts near halo centers. The ordering reverses, with 68.1\% and 70.9\% retained, respectively.

The survey response can even change the sign of the shift in the stack. A smaller fraction of high-DM field bursts reaches twice the S/N threshold. To test the effect, we vary the fluence distribution with DM using the observed S/N distributions (Appendix~\ref{app:select}). At full coverage the background term offsets less of the halo loss and \(\dmsc\) changes from \(-0.52\) to \(-7.22\,\dmu\). With the original fluence distribution and exact positions the background term more than compensates for the halo loss, giving \(\dmsc=+7.26\,\dmu\).

\subsection{Comparison with Nearby Galaxy Measurements}
\label{sec:kh}

For the baseband sample of \citet{khadir}, our estimated bias is smaller than the measurement uncertainty. They found a mean excess of \(119\pm44\,\dmu\) from 66 sightlines through halos within 50 Mpc. We apply their apertures and mass cuts to HECATE and approximate baseband localizations with exact positions. Retaining the intensity survey selection and a fixed mean cool column gives shifts of \(+12.6\,\dmu\) at full coverage and \(-2.2\,\dmu\) at quarter coverage (Appendix~\ref{app:compare}).

In their sample extending to 150 Mpc, the apparent scarcity of high-DM bursts near the most massive galaxies depends on the radial range (Figure~\ref{fig:mass}). We group the points in their Figure~A2 by projected separation \(x\) in units of their CGM radius and compare the fractions above two thresholds in extragalactic DM. At our primary threshold of \(1000\,\dmu\), the fractions are 0/27 at \(0.2\le x<0.8\) and 2/38 at \(1.5\le x<2\). At \(500\,\dmu\), they are 7/27 and 20/38. Extending the aperture to \(x=1\) adds 10 points, 7 of which reach this lower threshold. The deficit shrinks from 26.7 to 14.8 percentage points.

None of our four reference models reproduces this deficit. At \(500\,\dmu\) in the smaller aperture, they predict an excess of 13.4--19.8 percentage points (Figure~\ref{fig:mass}b). At \(f=1\) and fixed mean cool column, scattering removes 61\% of bursts detectable with halo dispersion alone, yet the high-DM fraction stays near 64\%. At \(f=1\) with mass scaling, varying the response outside the trigger calibration can reverse the sign, but the largest deficit is 8.3 percentage points. Uncertainties in the measured fractions and baseband selection limit this comparison (Appendix~\ref{app:compare}).

\subsection{Long Tails from Two Scattering Screens}
\label{sec:screen}

Using long tails to constrain scattering requires modeling pulse shape as well as detectability. A burst may already be scattered near its source when it encounters a foreground halo. For two exponential scattering responses with timescales \(a\) and \(b\), the late tail decays on the longer individual timescale. Replacing them with one screen of timescale \(a+b\) can leave the S/N nearly unchanged yet overpredict the long-tail fraction (Figure~\ref{fig:screen}).

We test this approximation in 725,760 paired waveform fits using noise from 39 sources. For two 2 ms screens and an offline S/N of 18, replacing the pair by a single 4 ms screen lowers the matched-filter S/N by 4.6\% but raises the long-tail fraction from 50.9\% to 69.3\%. In survey simulations using each template's S/N, restoring the two screens where calibrated reduces the predicted long-tail counts inside the apertures by 1.44 at full coverage and 0.31 at quarter coverage. These corrections cover only part of the sample and leave the trigger unchanged. Testing both effects together requires injections through the real-time search (Appendix~\ref{app:select}).

\subsection{A Test at Higher Frequencies}

At higher frequencies, weaker scattering should restore bursts in both the full-overlap and half-mass models. For a similar increase in counts, the stacked DM excess should rise more with full overlap because the recovered sightlines carry larger hot columns. Testing this prediction requires the same foregrounds, comparable sensitivity, and matched source redshift distributions to control the background DM. Precise localizations \citep{outriggers} would limit contamination of the control sample.

\begingroup
\let\internallinenumbers\relax
\begin{acknowledgments}
We used public data from the CHIME/FRB Collaboration and HECATE, together with measurements plotted by \citet{khadir}. AI tools assisted in the refinement of the manuscript text and computational code. The authors take full responsibility for the manuscript and code. This work was supported by the National Natural Science Foundation of China (grant Nos.~12625304, 12494575, and 12393812).
\end{acknowledgments}
\endgroup

\appendix
\section{Halo Geometry, Source Distances, and Gas Models}
\label{app:sky}

\subsection{Sightlines through Multiple Halos}

The halo radius sets the area over which we distribute the gas. We convert HECATE luminosity distances to angular-diameter distances in a flat Planck cosmology \citep{planck} and infer \(M_{200c}\) from the mean stellar-to-halo mass relation of \citet{moster} at redshift zero. For the aperture radii we retain their calibration, \(H_0=70.4\,{\rm km\,s^{-1}\,Mpc^{-1}}\) and \(\Omega_m=0.272\). We convert \(R_{200c}\) to \(\rv\) using a Navarro--Frenk--White profile of concentration eight and the virial overdensity relative to critical density \citep{nfw,bryan}.

In state~0, 31\% of true crossings intersect more than one halo. At full coverage, scattering removes 56.5\% of the bursts detectable in D behind multiple halos and 34.6\% behind a single halo. Among single-halo crossings, the mean cool column changes by less than 1\%. Preferentially losing bursts behind several halos lowers the mean across all crossings by 11.6\%.

Several galaxies along a sightline may share a common gas reservoir. To test for double counting, we link successive halos less than 5 Mpc apart along each sightline and retain only the most massive per group. This may also merge unrelated neighbors. At quarter coverage the burst loss falls from 20.0\% to 17.4\%, with 60.6\% of the summed cool column still missed.

\subsection{Positions and Source Distances}

We shift each localization map with the burst, preserving declination and the \(|b_{\rm Gal}|\) interval (edges \(25^\circ,45^\circ,65^\circ,90^\circ\)). To retain separate localization islands we sample offsets with weights proportional to exposure times one minus the published confidence level. We use seven precise positions and a Gaussian for one missing map. Position errors place 106.37 of the 329.78 expected true crossings in state~0 in the control sample. At \(f=1\) the halo and background terms in Equation~\ref{eq:stack} are \(-7.98\) and \(+7.46\,\dmu\) with measured positions. With exact positions they become \(-7.86\) and \(+15.11\,\dmu\) (Section~\ref{sec:profiles}).

Of 236 distinct FRBs in our compilation \citep[e.g.,][]{sharma24,kkohosts,connor25,sharma26}, 152 have secure or high-probability host associations. Excluding three with only photometric redshifts leaves 149 with spectroscopy or an independent distance. The latitude and DM cuts in Section~\ref{sec:data} leave 95 sources. Modeling the likely host of FRB 20200723B separately \citep{host723} leaves 94 calibrators with spectroscopic redshifts, six in our main sample. We use redshift distances for 92 and independent distances for two nearby hosts to limit peculiar velocity errors. The accompanying machine-readable table lists the sources, host associations, DMs, and distances.

We bin both calibrators and field templates by DM after disk subtraction alone, \(\dmexc+43\,\dmu\). The lower edges are 100, 200, 300, 450, 650, 900, 1200, and \(1800\,\dmu\). We estimate the fraction within 150 Mpc in each bin, adding half a count on either side to allow for sparse sampling. We sample distances separately from the two groups. Our reference model assumes equal chances of obtaining a host redshift for near and far sources at fixed DM. As a check, we use the 26 CHIME calibrators and assume distant hosts are three times as likely to enter the calibration, thus increasing the inferred nearby fraction. In the four highest bins, which lack CHIME calibrators, we retain the prior on the nearby fraction and use all surveys for the distant population. At fixed mean cool column and quarter coverage, this change reduces the fraction of bursts lost from 20.0\% to 19.2\%.

For potential hosts we use a wider HECATE sample than for foreground halos, extending to 150 Mpc and down to \(\mass=9.5\). We initially give each source within 150 Mpc a 70\% probability of having its host in this sample. We weight candidate hosts by \(M_\star^{1/2}\) and assume Gaussian offsets with median projected radius 3.3 kpc \citep{heintz20}. Observed positions and known hosts then constrain each bin's nearby and cataloged-host fractions. Appendix~\ref{app:likelihood} tests a lower background fraction of 65\%.

\subsection{Cloud Properties and Scattering Delays}

The covering fraction \(f\) sets how often a ray encounters a cloud complex. Given an encounter, the total path \(l\) through the spherical clouds has mean \(\bar l\) and variance \(r_c\bar l\), where \(r_c\) is the individual cloud radius \citep{jow}. To test the sensitivity to cloud size at fixed \(\bar l\), we decrease \(r_c\) from 10 to 0.3 pc. At quarter coverage and fixed mean cool column, the predicted number of detections inside the apertures changes by less than 0.02.

The local parameter \(\widetilde F\) sets the scattering strength within these clouds. For a Kolmogorov spectrum and identical cloud densities, \(\widetilde F=\epsilon^2/(l_o^{2/3}l_i^{1/3})\), where \(\epsilon\) is the rms fractional electron density fluctuation at the outer scale \(l_o\) and \(l_i\) is the inner scale \citep{ocker21,ocker22,ocker25,jow}. The path \(l\) already accounts for the volume filling factor. We adopt a value of \(\widetilde F\) without inferring the three quantities separately.

A halo at redshift \(z_\ell\) contributes \(\dm_{{\rm cool},\ell}=n_{e,{\rm c}}l/(1+z_\ell)\) and a delay at 600 MHz of
\begin{equation}
 \tau_\ell=0.12\,\mu{\rm s}\,\frac{3.11\,u_{\rm sc}}{(1+z_\ell)^3}
 \left(\frac{0.4}{0.6}\right)^4
 \frac{l}{\rm pc}\frac{D_{\rm eff}}{\rm Mpc}
 \left(\frac{n_{e,{\rm c}}}{0.01\,{\rm cm}^{-3}}\right)^2 ,
\end{equation}
where \(D_{\rm eff}=D_{A,\ell}(1-\chi_\ell/\chi_s)\) for comoving halo and source distances \(\chi_\ell<\chi_s\). A given deflection produces little delay if the halo lies close to the observer or to the source. The reference \(u_{\rm sc}=1\) uses \(\widetilde F=10^{-3}\,\unitf\) and equates the exponential timescale with the mean delay \citep{jow}. The factor \(3.11\) corresponds to a mean squared deflection of \(311\,\mu{\rm as}^2\) per pc at 400 MHz for the reference density. At fixed cool column the delay scales as \(u_{\rm sc}n_{e,{\rm c}}\). Setting \(u_{\rm sc}=1/6\) is thus equivalent to dividing \(\widetilde F\) by 6 at fixed density and pulse response. In a separate test, lowering \(n_{e,{\rm c}}\) to \(0.003\,{\rm cm^{-3}}\) at \(u_{\rm sc}=1\) reduces the loss at quarter coverage from 20.0\% to 13.6\%.

\subsection{Gas Masses and Projected Overlap}

For fully ionized gas we convert mean electron column to mass using area \(\pi\rv^2\) and \(1.17m_p\) per electron. The reference \(8\,\dmu\) uses less than 66\% of \(M_{\rm ns}\) in every virial aperture. With mass scaling, 20\% of the ionized gas is cool. Varying this share from 5\% to 50\% raises the loss at quarter coverage from 9.2\% to 20.0\%. At the upper end the trigger calibration covers only 83\% of the weight on rays with added scattering.

The reference hot gas density varies as \([1+(r/0.2\rv)^2]^{-1}\) within \(\rv\), with a finite central density and an approximately \(r^{-2}\) decline outside the core. At fixed cool column and quarter coverage, a uniform projected hot column changes \(d_{\ds}\) from 18.13 to \(17.69\,\dmu\). In the test of a centrally concentrated cool phase (Section~\ref{sec:profiles}), we make \(\bar l\) proportional to the projected hot column, preserving its average over the disk. At quarter coverage, 65.9\% of the summed cool column is then lost.

To vary the projected overlap at fixed expected hot mass, we redistribute a fraction \(\rho\) of the smooth hot gas onto sightlines covered by clouds. At each impact parameter we multiply the smooth column by \(1-\rho+\rho I/f\), where \(I=1\) on covered sightlines and zero elsewhere. Since \(\langle I\rangle=f\), the average multiplier is unity. Full overlap (\(\rho=1\)) quadruples the covered column at \(f=1/4\) and leaves no hot gas on uncovered sightlines. The disjoint limit uses \((1-I)/(1-f)\) to confine the hot gas to uncovered sightlines. These limits describe projected columns without imposing hydrostatic equilibrium.

At quarter coverage, \(d_{\ds}\) declines from \(20.3\,\dmu\) for disjoint projections to \(18.1\,\dmu\) for smooth gas, \(15.0\,\dmu\) at \(\rho=0.5\), and \(12.1\,\dmu\) at full overlap. The loss of bursts stays within 0.2 percentage points of 20\%. For comparison, we halve the smooth hot column everywhere in the half-mass model, giving \(d_{\ds}=11.9\,\dmu\).

\section{Trigger Selection and Tail Recovery}
\label{app:select}

\subsection{Field Templates and Trigger Weights}

All 965 controls enter the observed mean DM. To limit contamination of pulse templates by foreground halos, we first select the 892 controls outside the comparison apertures of Appendix~\ref{app:compare}. For 295 of these, fewer than 5\% of localization draws intersect either set of halos. Sampling these 295 uniformly within DM bins preserves correlations among pulse properties. Using all 892 changes the missed fraction of the summed cool column at quarter coverage from 62.6\% to 61.6\%.

Six additional field bursts below the DM cut share the lowest bin's distance and sky distribution. We give them \(6/892\) of the above-cut weight to model entry into the sample after halo dispersion. Omitting or tripling their weight changes \(\dmsc\) at quarter coverage from \(-4.54\) to \(-4.78\) or \(-4.06\,\dmu\), respectively. This procedure cannot recover populations absent from the catalog.

Since the field bursts have already triggered, we weight each by the change in its chance of detection. Let \(P_0\), \(P_{\doff}\), and \(P_{\ds}^{\rm raw}\) be the CHIME/FRB trigger probabilities without the target halos, with their DM alone, and with both DM and scattering \citep{selection,selectioncode}. At fixed fluence we assume that adding scattering can only reduce detectability. Before applying the DM cut in each state, we use
\begin{equation}
 W_j=\frac{\int_{\cal A} \mathcal F^{-\alpha}P_j\,d\ln\mathcal F}
                 {\int_{\cal A} \mathcal F^{-\alpha}P_0\,d\ln\mathcal F},
 \qquad P_{\ds}=\min(P_{\doff},P_{\ds}^{\rm raw}) .
\end{equation}
Here \({\cal A}\) includes incident fluences \(\mathcal F\) between \(0.1\) and \(10^4\) Jy ms for which \(P_0\) is calibrated. The ratio \(W_{\ds}/W_{\doff}\) gives \(q\) in Equation~\ref{eq:cov} for bursts detectable in D. We adopt \(\alpha=1.07\) from the Catalog 2 fit in Table~2 of \citet{selection}, taking \(N(>\mathcal F)\propto\mathcal F^{-\alpha}\). Using individual catalog fluences instead gives \(\dmsc=-11.86\) and \(-7.46\,\dmu\) for \(f=1\) and \(1/4\), respectively. The data accompanying Table~\ref{tab:transfer} include this and other variations of the gas and survey models.

\subsection{Sensitivity to Burst Properties}

At initial total DM \(\le650\,\dmu\), 48.9\% of 174 templates reach S/N 24, compared with 34.7\% of 121 at higher DM. Cumulative power-law fits above S/N 12 motivate the values \(\alpha=1.25\) and 1.62 for the two groups in Section~\ref{sec:profiles}. We also test 0.92 and 1.29, keeping the same difference between slopes. Beam response and pulse width limit how well S/N traces fluence.

In the 3 ms test of Section~\ref{sec:bias}, we weight the 295 templates to match the sample counts in the eight DM bins of Appendix~\ref{app:sky}. The mean background DM rises by \(19.2\,\dmu\) when we add scattering alone. To isolate the DM dependence of the trigger, we repeat the test with a common intrinsic full width at half maximum (FWHM) of 1.5 ms and an initial scattering time of 0.3 ms. The shift is then \(+24.0\,\dmu\).

Along with fluence, we supply the trigger model with the total observed DM, the Gaussian FWHM, and the scattering time at 1 GHz (\(0.6^4\ts\)). Using the Gaussian standard deviation instead of FWHM changes the sign of the small shift at full coverage, giving \(\dmsc=+0.16\,\dmu\). The full-overlap and half-mass models still give similar \(d_{\ds}\), 12.13 and \(11.97\,\dmu\), respectively. For 149 templates the catalog reports zero because no scattering time was fitted. We assign these templates \(\ts=0.3\) ms. Using 0.1 or 1 ms changes the loss at quarter coverage from 20.0\% to 20.5\% or 19.0\%.

\subsection{Bounds Outside the Trigger Calibration}

We restrict the trigger model to the range covered by injections and a total \(\ts\le30\) ms. Beyond either limit we carry forward the last calibrated probability. Two of 301 templates lack an initial calibration and retain unit weight. To bound the losses, we fix D and the calibrated part of DS. For each uncalibrated contribution with positive added delay, we allow anything from complete loss to complete survival. To bound a mean, we include the lowest or highest values first. At quarter coverage with smooth hot gas this frees 1.48\% of the D weight on true crossings. The fraction of the summed cool column lost then ranges from 58.3\% to 65.2\%. Survivors retain 71.9\%--76.7\% of the mean halo column for smooth gas and 37.0\%--47.0\% for full overlap.

\subsection{Tail Recovery and the Two-Screen Test}

Tail recovery is a separate measurement conditional on detection. We test our pulse fits against the catalog classifications \citep{fitburst} for 45 bursts from 39 sources. With each test source excluded from training, we recover 13 of 15 long tails with no false positives among 30 other bursts. We then use 1,507,968 injections into off-burst noise to measure recovery as a function of delay, width, pulse multiplicity, and S/N. We scale the measured Bonsai S/N inversely with the square root of the broadened rms width. Within each template DM bin we match the predicted and observed field tail fractions at zero added delay and apply the same adjustment at all delays.

For two screens with unit-area exponential responses of timescales \(a\) and \(b\), the convolution \(h\) satisfies \(\int h^2dt=1/[2(a+b)]\). In white noise an optimal filter therefore gives the same S/N for a scattered impulse as for one exponential of timescale \(a+b\). We test finite pulses in 72 noise windows from 39 sources, using the same fluence, spectral envelope, mask, and noise for each comparison (Figure~\ref{fig:screen}). As a separate test of how the delays combine, we use the larger of the initial and summed foreground delays. For the smooth hot atmosphere and fixed mean cool column, \(\dmsc\) then changes from \(-0.52\) to \(-0.08\,\dmu\) at \(f=1\) and from \(-4.54\) to \(-3.85\,\dmu\) at \(f=1/4\).

To estimate the change in survey counts, we combine the foregrounds into one screen and use the template's Bonsai S/N to approximate its initial offline S/N. We consider classifiable detections inside the apertures with a calibrated trigger and positive added delay. The injection grid covers 35.8\% of their weight at full coverage and 42.5\% at quarter coverage. We adjust tail probabilities only within this grid, leaving trigger probabilities unchanged. If we fix the two-screen S/N at 18 instead, the predicted long-tail counts fall by 3.13 and 0.61, respectively.

\section{Model Comparisons and the High-DM Fraction}
\label{app:likelihood}

\subsection{Information from Counts, DMs, and Long Tails}

We compare the two covering fractions using the seven position bins of Section~\ref{sec:data}. Splitting the detections at \(\dmexc=500\) and \(1000\,\dmu\) gives 687, 438, and 165 bursts, in order of increasing DM. Of these, 97, 94, and 46 have measured long tails. For the likelihood we group the 14 unclassified detections with all other bursts without a measured long tail. They remain excluded from the descriptive fractions in Figure~\ref{fig:joint}b.

The joint test (All in Figure~\ref{fig:joint}c) uses six classes, two tail categories in each of three DM bins. For each class we hold its survey total fixed and draw counts across the seven position bins from a multinomial distribution. The same correlated Gaussian offsets in log exposure apply to all classes. For the other three tests based on counts, we combine the unused classes before normalizing the position probabilities. The counts alone fix only the survey size. Splitting the counts by DM (+DM) fixes the three DM totals. Splitting them by tail classification (+Tails) fixes the two tail totals.

The conditional test (Fixed \(N\)) asks where the long tails occur given the observed count \(n_{rm}\) in each position bin \(r\) and DM bin \(m\) and the total \(K_m\) of long tails in that DM bin. If \(\omega_{rm}\) is the model odds of a long tail versus any other detection, the counts \(k_{rm}\) of long tails follow
\begin{equation}
 {\cal P}_m({\bf k})=\frac{1}{Z_m}\prod_r \binom{n_{rm}}{k_{rm}}\omega_{rm}^{k_{rm}},
 \qquad \sum_r k_{rm}=K_m .
\end{equation}
We compute \(Z_m\) by summing over allowed allocations for each model. Exposure factors common to both labels cancel. In order of increasing DM, we observe 27, 21, and 13 long tails inside the apertures. For a fixed mean cool column and the nominal tail calibration, full coverage predicts 35.1, 31.1, and 14.8 under these conditions, compared with 29.4, 26.1, and 12.8 at quarter coverage.

\subsection{Model Selection and Significance}

We evaluate the likelihood \({\cal L}\) of the data and each simulated catalog at the nominal recovery calibration with no additional exposure offset. We compare covering fractions with
\begin{equation}
 T=2\ln\!\left[\frac{{\cal L}(f=1/4)}{{\cal L}(f=1)}\right].
 \label{eq:coverage}
\end{equation}
Positive \(T\) favors quarter coverage. For Figure~\ref{fig:joint}c we use the sign of \(T\) to select a model, splitting ties equally. The error rate is the mean of the two probabilities of selecting the wrong covering fraction. To assess the observed preference, we instead count full-coverage simulations with \(T\ge T_{\rm obs}\). We add one to both this count and the number of simulations before taking their ratio to estimate the one-sided \(p\)-value.

At fixed calibration we simulate \(10^5\) surveys per covering fraction. To propagate uncertainty in tail recovery, we resample the sources used to calibrate tail recovery and vary the S/N conversion and tail recognition probabilities together. We use each of 2,048 calibrations across all position bins and both models, drawing 50 surveys per model per calibration. With this uncertainty included and a fixed mean cool column, the joint test gives \(T_{\rm obs}=21.26\) and \(p=0.0015\). Holding the 21 counts fixed gives \(T_{\rm obs}=9.18\) and \(p=0.010\). With mass scaling the corresponding probabilities are 0.0089 and 0.047.

To test the sensitivity to source distance and scattering strength, we hold the recovery calibration fixed. The conditional \(p\)-values are then 0.00107 for fixed mean cool column and 0.0134 for mass scaling. Placing 65\% of sources far behind every halo and the rest in front of all halos raises them to 0.039 and 0.105. Dividing the foreground delays by 6 at the reference distances gives 0.330 and 0.236. For a fixed mean cool column this reduction also raises the joint \(p\)-value from 0.00037 to 0.157.

\subsection{The High-DM Fraction}

The fraction with \(\dmexc\ge500\,\dmu\) is 142/325 inside the apertures and 461/965 outside, a difference of \(-4.1\) percentage points. For quarter coverage with fixed mean cool column and fixed recovery, the joint model predicts \(+5.2\) percentage points at the observed class totals. The overall multinomial deviance gives \(p=0.543\). We also check four summaries, the total inside the apertures and the inside-minus-outside differences in long-tail fraction and in the fractions reaching each DM threshold. Here and in the sky randomizations below, we divide the long-tail count by all detections, as in the likelihood. The largest absolute standardized residual occurs at \(500\,\dmu\) (exploratory \(p=0.018\) across the four summaries).

The discrepancy is strongest in the nearest distance bin (0.5--20 Mpc), where 53 of 131 bursts reach \(500\,\dmu\). We randomize right ascensions according to exposure at fixed burst properties. Twice the smaller tail probability gives a pointwise \(p=0.0083\). Using the largest absolute standardized deviation across three distance bins and five statistics (count, mean DM, long-tail fraction, and both high-DM fractions) gives \(p=0.081\). Excluding M31 leaves 37 of 83 (\(p=0.203\) pointwise). Of 48 bursts assigned to M31, 16 reach the threshold. The short distance to M31 limits the delay. In simulations with only M31 scattering the pulses, the difference in high-DM fraction between bursts assigned to M31 and the controls changes by just \(+0.10\) and \(+0.02\) percentage points at full and quarter coverage. We use a common control sample, while \citet{kahinga26} use matched controls.

\subsection{Foreground Scattering and Uniform Losses}

The search for a scattering signal uses two annuli (0--125 and 125--250 kpc) per distance bin. In each of 10,000 simulations without a screen we refit nuisance rates and record the largest improvement in the likelihood of counts and tails over 51 models. In 1,377 simulations the improvement equals or exceeds the observed value.

For comparison, suppose that every detectable burst behind one or more virial apertures has the same probability of falling below the detection threshold. We count each true crossing once, including those assigned to the control sample by localization errors. Inverting one-sided likelihood-ratio tests at fixed survey size with correlated exposure errors gives a 95\% upper limit of 37.3\% on this uniform loss probability. Both this calculation and the signal search hold burst DMs fixed. The cloud models in Table~\ref{tab:transfer} evaluate detectability after adding halo dispersion and allow the loss probability to vary with the intervening gas.

\subsection{Distinguishing the Two Hot Gas Distributions}

The difference in \(d_{\ds}\) between the full-overlap and half-mass models is \(0.25\,\dmu\). Resampling field templates in pairs across the two models within DM bins gives a 95\% interval of \([-0.07,0.60]\,\dmu\) from 4,096 draws. Restoring the \(14.49\,\dmu\) baseline from burst properties and local hosts gives predicted inside-minus-outside contrasts of 26.62 and \(26.36\,\dmu\), respectively. Both models overpredict the relative abundance of high-DM bursts near galaxies.

We simulate \(10^5\) surveys per hot gas distribution at fixed tail recovery and apply the joint likelihood to these two models. With equal prior probabilities the success rate is 56.5\%. When the full-overlap model holds, 9.7\% of surveys reject the half-mass model at the 5\% level.

\section{Comparison with the Baseband Sample}
\label{app:compare}

The two baseband measurements in Section~\ref{sec:kh} use different foreground samples and localization criteria. The mean excess requires the entire localization area to lie within the aperture. The radial profiles use the probability of a burst falling in each bin. We assume exact positions and the intensity survey selection in both cases.

Following \citet{khadir}, we take \(R_{\rm CGM}=220\,{\rm kpc}\,10^{(\mass-10.3)/5}\) and assign each direction to the galaxy with the smallest \(x=D_L\theta/R_{\rm CGM}\). For the mean excess we select 3,073 HECATE galaxies at 1--50 Mpc with \(10\le\mass\le11.5\). For the radial profiles we select 74,038 at 1--150 Mpc with \(9.5\le\mass\le11.5\). We check both target and control sightlines for all intervening halos from the wider sample. We distribute cool gas within \(R_{\rm CGM}\) and include hot gas out to \(\min(\rv,R_{\rm CGM})\).

To isolate the effect of the Galactic DM correction in Section~\ref{sec:data}, we take the fitted intensity DM or, if missing, the Bonsai DM for each burst. We subtract the NE2025 disk contribution out to 50 kpc and the halo DM predicted at the Galactic longitude and latitude of the burst \citep{ne2025,yt20}. The baseband points use these foregrounds with phase-optimized or maximum-S/N DM.

We extracted the points from Figure A2 of \citet{khadir} (version 1) and checked the radii against Figure A1. Their \(\dm_{\rm E}\) uses a direction-dependent Galactic halo contribution. Our \(\dmexc\) uses a constant. We count 112 and 222 plotted markers in the two highest mass bins, respectively, while their caption reports 110 and 217 sightlines. Without source identifiers we retain all markers in Figure~\ref{fig:mass} and test deleting any two in the highest mass bin. We assign points to radial intervals by their plotted centers. These intervals use \(R_{\rm CGM}\) from \citet{khadir} and differ from the virial bins in Section~\ref{sec:data}. For each interval we compare both covering fractions at fixed mean cool column and with mass scaling.

Before extracting the points we chose \(1000\,\dmu\) as the primary threshold and \(500\,\dmu\) as a sensitivity check. Comparing \(0.2\le x<0.8\) with \(1.5\le x<2\) gives one-sided Fisher probabilities of 0.338 and 0.028, respectively. At the lower threshold, deleting any two markers leaves a deficit of 24.1--32.6 percentage points. Including all points out to \(x=1\) from the same inner boundary gives \(p=0.146\) and changes the inner minus control mean DM from \(-62\pm65\) to \(+10\pm67\,\dmu\). These pointwise tests share bursts and use apertures motivated by the published profile.

At \(500\,\dmu\), the odds of high DM in the smaller aperture relative to the control annulus are \((7/20)/(20/18)=0.315\). Suppose the two samples initially had the same high-DM fraction and only the inner sample lost bursts. The survival probability for high-DM bursts would then have to be 31.5\% of that for low-DM bursts. Reducing the fraction from \(p_{\rm out}=20/38\) to \(p_{\rm in}=7/27\) requires losing at least \((p_{\rm out}-p_{\rm in})/(1-p_{\rm in})=36.1\%\) of the inner bursts, with all low-DM bursts retained at this minimum.

In the simulations with exact positions, no sightline in this control annulus crosses a target halo. The inner sample already has a higher fraction of high-DM bursts in D. At fixed mean cool column, adding scattering multiplies the inner-to-control odds ratio by 1.019 at full coverage and 0.935 at quarter coverage. Varying the uncalibrated survival probabilities (Appendix~\ref{app:select}) gives ranges of 0.956--1.065 and 0.889--1.005, respectively.

With mass scaling and full coverage, \(39\%\) of the weight on inner sightlines with added scattering has \(\ts>30\) ms before applying the DM cut and trigger response. Varying the uncalibrated survival probabilities gives multipliers from 0.31 to 3.46. Since the odds ratio in D is already 2.30, even the lowest multiplier leaves a ratio of 0.71 in DS. The largest deficit in this test is 8.3 percentage points. These bounds apply to our model of the intensity survey. The baseband selection and the uncertainty in the plotted fractions limit the comparison.

\bibliographystyle{aasjournal}
\bibliography{references}
\end{document}